\documentclass[a4paper,11pt]{article}
\pdfoutput=1
\usepackage{fullpage}
\usepackage{graphicx}
\usepackage{float}
\usepackage{rotating}
\usepackage[hidelinks]{hyperref}
\usepackage[font={bf,small}]{caption}
\usepackage{amsfonts}
\usepackage{amssymb,amsmath,amsthm}
\theoremstyle{definition}
\newtheorem{definition}{Definition}[section]

\usepackage{authblk}

\usepackage{wrapfig}
\usepackage{enumerate}
\usepackage{titlesec}
\titleformat*{\section}{\Large\bfseries}
\titleformat*{\subsection}{\large\bfseries}
\titleformat*{\subsubsection}{\normalsize\bfseries}
\titlespacing*{\section}{0pt}{3.5ex plus 1ex minus .2ex}{2.3ex plus .2ex}
\titlespacing*{\subsection}{0pt}{3.25ex plus 1ex minus .2ex}{1.5ex plus .2ex}
\titlespacing*{\subsubsection}{0pt}{3.25ex plus 1ex minus .2ex}{1.5ex plus .2ex}
\usepackage{geometry}
\usepackage{enumitem}
\usepackage{xcolor}
\usepackage{soul}
 \DeclareMathSizes{10}{10}{9}{8}
 \usepackage{textgreek}

\usepackage[firstinits=true,backend=bibtex,doi=false,isbn=false,url=false,sorting=none,maxcitenames=1,maxbibnames=4]{biblatex}

\AtBeginBibliography{\footnotesize}
\renewbibmacro{in:}{}

\begin{document}
\title{\vspace*{-2ex}{\bf{Latent Position Models of Gene Coregulation Networks}}}
\date{}
\author[1*]{Thomas E. Bartlett}
\affil[1]{Department of Statistical Science, University College London, U.K.}
\affil[*]{thomas.bartlett.10@ucl.ac.uk}

\maketitle

\begin{abstract}
We propose a mathematical-biological model of gene coregulation, with a nonparametric Bayesian procedure to fit this model. We fit this gene coregulation model to a large meta-study consisting of around $200000$ single-cell samples from individuals at risk of breast cancer, and from the general population. We then propose a latent position model of the gene coregulation network, and we interpret our inferences from data, by utilising recent advances in stochastic networks modelling.
\end{abstract}

\vspace*{2ex}

\section{Introduction}

Mathematical-statistical models of stochastic networks \cite{hoff2002latent} are increasingly important as an intermediate step in modelling data with certain characteristics, to adapt these data to an ideal format for modern unsupervised learning algorithms \cite{Whiteley2026Statistical}. We have previously used stochastic networks theory as the methodological foundation \cite{bartlett2025stochastic} to improve unsupervised learning from sparse non-negative genomic data matrix $\mathbf{X}\in\mathbb{Z}_{\geq0}^{n\times p}$ by modelling $X_{ij}\sim f(\boldsymbol{\theta}^{(i)},\boldsymbol{\phi}^{(j)})$, where $\boldsymbol{\theta}^{(i)},\boldsymbol{\phi}^{(j)}\in\mathbb{R}^d$ are \emph{latent positions} corresponding (respectively) to cells $i\in\{1,...,n\}$ and genes $j\in\{1,...,p\}$. Intuitively, these latent spaces characterise similarities and differences between cells (space of $\boldsymbol{\theta}$) or genes (space of $\boldsymbol{\phi}$). In this paper, we extend this latent position model to 3D arrays in order to model \emph{gene coregulation}. 

Network models are a natural way to describe and analyse patterns of interactions (represented by network edges) between genes and their protein-products (represented by network nodes). An important interaction of this type is \emph{gene regulation}, in which the protein-product of one gene (called a \emph{transcription factor}) influences the output level of the protein-product of another gene (the \emph{target-gene}). Inferring which transcription factors (TFs) regulate a target-gene from simultaneous measurements of their activation or \emph{expression} levels can be achieved by regressing the target-gene expression level on the expression levels of the TFs, using variable selection methodology \cite{dobra2004sparse}. This procedure (the \emph{target-gene method}) is repeated with each gene as the target-gene, for every gene genome-wide, to infer the \emph{gene regulatory network} (GRN). Previous studies have used Efron's bootstrap for estimating uncertainty in GRN inference \cite{pe2005bayesian,alanis2023mica}; here, as a nonparametric alternative we use the Bayesian bootstrap \cite{rubin1981bayesian} for GRN inference, as follows.

We carry out nonparametric Bayesian GRN inference with the set of edges in the GRN as the estimand. Assuming exchangeability (of samples/cells of the same type), De Finetti's representation theorem \cite{definetti1980foresight} means that we can view the posterior predictive as marginalising a straightforward factorisation over posterior draws and predictive likelihoods \cite{berti2004limit}. Assuming predictive coherence (Martingale condition), it then follows from Doob’s consistency theorem \cite{doob1949application} that estimators calculated from such posterior predictive samples will follow the posterior distribution of the estimator conditional on the original data \cite{lijoi2004extension}. Drawing these posterior predictive samples based on the original data before calculating the estimator, then corresponds to drawing Bayesian bootstrap samples of that estimator based on the same data (the \emph{nonparametric predictive}) \cite{fong2019scalable}, motivating the approach that we use here. 

Empirical results from the application area have shown that tree-based regression methods such as xgboost are the most successful in GRN inference \cite{Moerman2019}, although we note that Doob's consistency theorem has not yet been formally shown to extend to estimators derived from tree-based regression. We also note that this nonparametric approach to posterior estimation is particularly robust to model misspecification, which is very important in genomic data applications. The Bayesian bootstrap approach is more robust to model misspecification than using the corresponding Dirichlet process prior (with empirical base-distribution and concentration parameter $\alpha>0$); i.e. setting sample weights as $n+\alpha$ multiplied by a draw from a $\text{Dir}(1+\alpha/n,1+\alpha/n,...,1+\alpha/n)$, instead of $n$ multiplied by a draw from $\text{Dir}(1,1,...,1)$ as in the Bayesian bootstrap. However, an alternative that would further increase robustness to model misspecification compared to the Bayesian bootstrap (by selecting more different combinations of variables over the posterior draws) is a type of coarsened nonparametric posterior that sets sample weights as (effective sample-size) $\alpha$ multiplied by a draw from $\text{Dir}(\alpha/n,\alpha/n,...,\alpha/n)$ \cite{newton2021weighted}, $\alpha\in[1,n)$, subject also to tuning $\alpha$ via a suitable risk-function \cite{lyddon2019general}.

In Section \ref{methodsSection} we define our mathematical model of gene coregulation, and we describe how we fit this model by estimating the posterior co-inclusion probabilities of variables (i.e., TFs) in target-gene regression. Then in Section \ref{resultsSection}, we describe the results of fitting this model to data from individuals at elevated risk of breast cancer, and from the general population, and we use a latent position model to determine genome-wide patterns of coregulation.

\section{Methods}\label{methodsSection}

We use the Bayesian bootstrap to estimate posterior distributions in tree-based (xgboost) target-gene regression. Then from the corresponding posterior co-inclusion probabilities, building on the Cartesian credible set (CCS) framework \cite{griffin2025expressing}, we infer \emph{gene coregulation} according to the following mathematical-biological model.

\begin{definition}
{\it
 Let $\mathcal{G}$ denote a graph that models a directed {\it gene regulatory network}, and let $\mathrm{Pa}_\mathcal{G}(j)$ represent the parents of node/gene $j$ in $\mathcal{G}$, $j\in\{1,...,p\}$. Then, if node/gene $k\in\mathrm{Pa}_\mathcal{G}(j)$ for any $j$, the protein encoded by gene $k$ is said to be a {\it transcription factor} (TF). That is, this TF protein may cause the activation or deactivation of gene $j$ by physically binding to the regulatory DNA of gene $j$. Defining $G$ as the set of indices of the random variables (RVs) modelled by graph $\mathcal{G}$, where each of these RVs models the gene expression level $X_j$ of gene $j$, then $k\in G'\subset G$, where $G'$ is the set of indices of the RVs that model the expression levels of all genes that encode TF proteins. If $k,l\in\mathrm{Pa}_\mathcal{G}(j)$, then TF-encoding genes $k$ and $l$ are said to {\it coregulate} gene $j$. Hence, we define the (symmetric, binary) coregulation adjacency matrix for gene $j$ as $\mathbf{A}^{(j)}\in\{0,1\}^{\left|\mathrm{Pa}_\mathcal{G}(j)\right|\times\left|\mathrm{Pa}_\mathcal{G}(j)\right|}$, where $|\cdot|$ denotes cardinality. If $k$ and $l$ coregulate $j$, then $A_{kl}^{(j)}=1$; otherwise, $A_{kl}^{(j)}=0$. 
}
\end{definition}

\noindent
We hence estimate $A_{kl}^{(j)}$ as follows. If $X_j$ is the response, and $X_k$ and $X_l$, $k,l\in G$, are two of the predictors in an xgboost regression model used for variable-selection, then $\hat{A}_{kl}^{(j)}=1$ if $k$ and $l$ are selected in the same model, or $\hat{A}_{kl}^{(j)}=0$ otherwise. To infer GRN structure, we infer network edges (i.e., gene regulations), by selecting variables according to xgboost importance-gain thresholds that we optimised previously for network inference \cite{bartlett2026inferring}. Hence, we draw $B$ posterior samples $\hat{A}_{kl}^{(j)(b)}$, $b\in\{1,...,B\}$ with the Bayesian bootstrap, then compute expected co-inclusion probabilities $\widehat{\mathbb{E}A}_{kl}^{(j)}=\frac{1}{B}\sum_{b=1}^B\hat{A}_{kl}^{(j)(b)}$, for genes $j\in\{1,...,p\}$, and pairs of TFs $k,l\in\{1,...,p'\}$. 

TFs act together in a coordinated way to carry out specific biological functions that we infer from patterns of gene coregulation. We infer such patterns of coregulation genome-wide by using a latent position model to carry out unsupervised learning of similar connectivity patterns of TFs. Hence, we fit the latent position model to the estimated gene coregulation network and corresponding adjacency matrix $\widehat{\mathbb{E}\mathbf{A}^\star}\in[0,1]^{p\times p'\times p'}$, which has entries $\widehat{\mathbb{E}A^\star}_{jkl}=\widehat{\mathbb{E}A}_{kl}^{(j)}$, $j\in\{1,...,p\}$, $k,l\in\{1,...,p'\}$. 

\section{Results}\label{resultsSection}

We applied the proposed methodology as a novel approach to inference of gene coregulation patterns (Section \ref{methodsSection}). To do so, we used XGBoost for random-forests variable selection under the target-gene framework \cite{dobra2004sparse}. We applied this approach to single-cell RNA-sequencing data combined from seven studies of individuals at risk of breast cancer \cite{pal2021single,murrow2022mapping,gray2022human,twigger2022transcriptional,nee2023preneoplastic,kumar2023spatially,reed2024single}, in a multi-modal analysis also incorporating epigenomic data \cite{pellacani2016analysis} to improve the accuracy of the GRN inference, as we have described previously \cite{bartlett2026inferring}. Women who carry a mutation in the {\it BRCA1} ({\it FANCS}) or {\it BRCA2} ({\it FANCD1}) genes have a much increased risk of acquiring breast cancer during their lifetime \cite{kuchenbaecker2017evaluation}. Hence, morphologically normal cells from {\it BRCA1/2} mutation carriers are likely to harbour pre-cancerous genomic changes. Thus, a promising area of breast cancer research is based on comparisons of healthy cells from {\it BRCA1/2} mutation carriers (BRCAmut), with cells from {\it BRCA1/2} wild-type (WT) individuals. In this work, we have made such a comparison for the first time in a study of coregulation in GRNs, to understand more about how gene coregulation may be altered in the at-risk (BRCAmut) population. 

\begin{figure}[!b]
    \vspace*{-2ex}
    \centering   
    \includegraphics[width=0.95\linewidth]{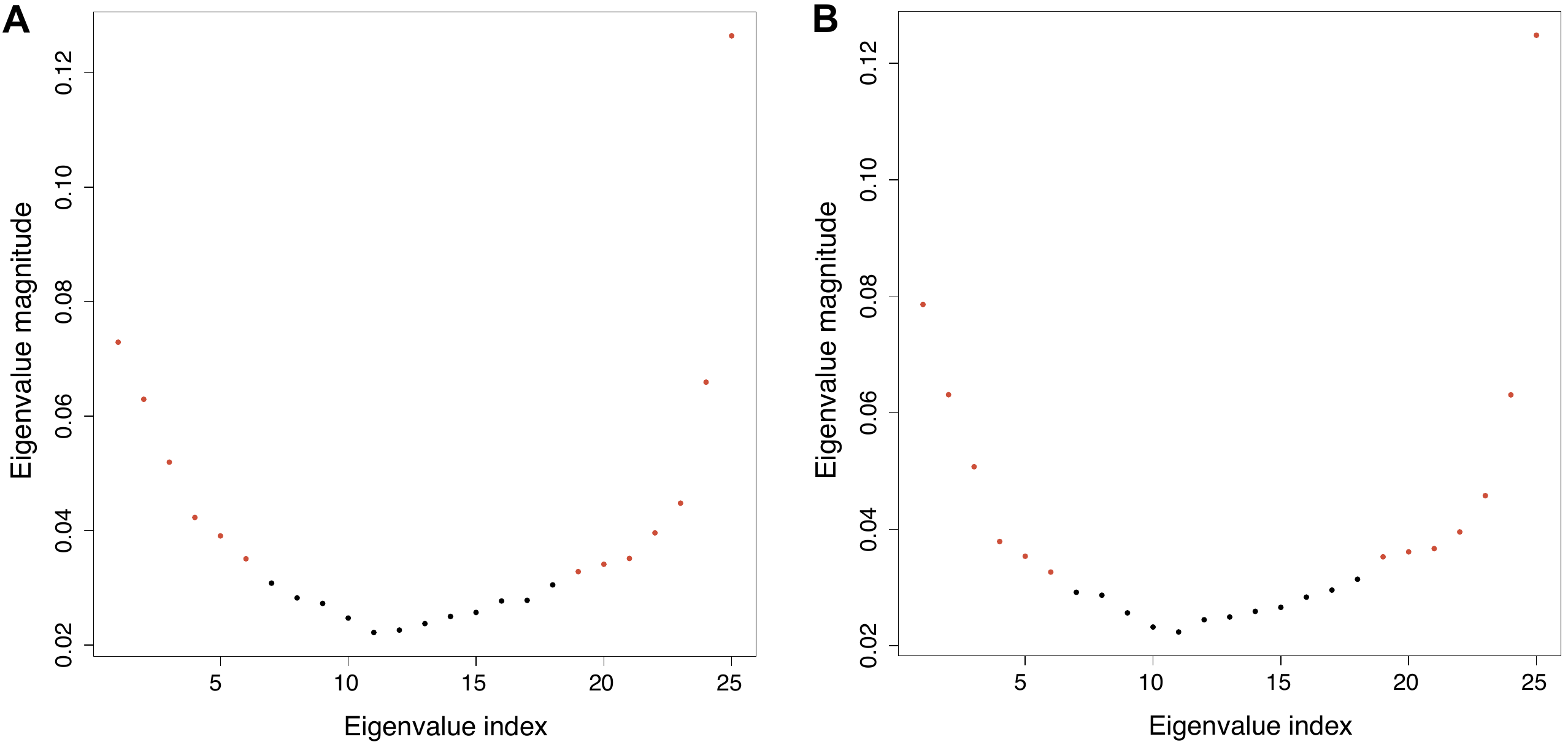}
    \vspace*{-1ex}
    \caption{Eigenvalue distributions for the GDRPG model fitted to the estimated genome-wide coregulation adjacency matrices $\widehat{\mathbb{E}\mathbf{A}_p}$, as shown in Figure \ref{GRPRGadj}. for (a) {\it BRCA1/2} wild-type (WT) individuals $\widehat{\mathbb{E}\mathbf{A}_p}^\text{WT}$, and (b) for individuals with {\it BRCA1/2} mutations (BRCAmut) $\widehat{\mathbb{E}\mathbf{A}_p}^\text{BRCAmut}$. Red indicates eigenvalues corresponding to selected eigenvectors; with the most postive eigenvalues on the left, and the most negative on the right of the plots.}
    \label{lseEVs}
    \vspace*{-3ex}
\end{figure}

We analysed data for $p=19995$ genes (mRNA transcripts), including those encoding $p'=413$ TFs, in $N=70725$, $N=65786$, and $N=57906$ samples (cells) from (respectively) 11 {\it BRCA1} ({\it FANCS}) mutation carriers, 5 {\it BRCA2} ({\it FANCD1}) mutation carriers, and 18 {\it BRCA1} / {\it BRCA2} wild-type individuals. To do so, we drew $B=91776$ posterior samples $\hat{A}_{kl}^{(j)(b)}$, $b\in\{1,...,B\}$ (Section \ref{methodsSection}),  then estimated posterior summaries as mean co-inclusion probabilities $\widehat{\mathbb{E}A}_{kl}^{(j)}=\frac{1}{B}\sum_{b=1}^B\hat{A}_{kl}^{(j)(b)}$, for genes $j\in\{1,...,p\}$, and pairs of TFs $k,l\in\{1,...,p'\}$. TFs act together in a co-ordinated manner to carry out specific biological functions. To identify such patterns of gene coregulation, we inferred groupings of TFs according to similar connectivity patterns in the estimated gene coregulation network represented by the adjacency matrix $\widehat{\mathbb{E}\mathbf{A}^\star}\in[0,1]^{p\times p'\times p'}$, which has entries $\widehat{\mathbb{E}A^\star}_{jkl}=\widehat{\mathbb{E}A}_{kl}^{(j)}$, $j\in\{1,...,p\}$, $k,l\in\{1,...,p'\}$. To identify genome-wide patterns of coregulation, we flattened $\widehat{\mathbb{E}\mathbf{A}^\star}\in[0,1]^{p\times p'\times p'}$ to obtain $\widehat{\mathbb{E}\mathbf{A}_p}\in[0,1]^{p'\times p'}=\frac{1}{p}\sum_{j=1}^p\widehat{\mathbb{E}\mathbf{A}^\star}_{j::}$, where $:$ means all indices of the corresponding array dimension. To estimate $\widehat{\mathbb{E}\mathbf{A}_p}$ we used a total of $19995\times91776=1.84\times10^9$ XGBoost model fits, both for WT $\left(\widehat{\mathbb{E}\mathbf{A}_p}^\text{WT}\right)$, and for BRCAmut $\left(\widehat{\mathbb{E}\mathbf{A}_p}^\text{BRCAmut}\right)$. As a noise-reduction step before subsequent analyses, we set to 0 any entries of $\widehat{\mathbb{E}\mathbf{A}_p}^\text{WT}$ or $\widehat{\mathbb{E}\mathbf{A}_p}^\text{BRCAmut}$, for which the corresponding pair of TFs appeared in fewer than $10^6$ model fits.

\begin{figure}[!b]
    \centering
    \vspace*{-2ex}
    \hspace*{-2ex}\includegraphics[width=1.03\linewidth]{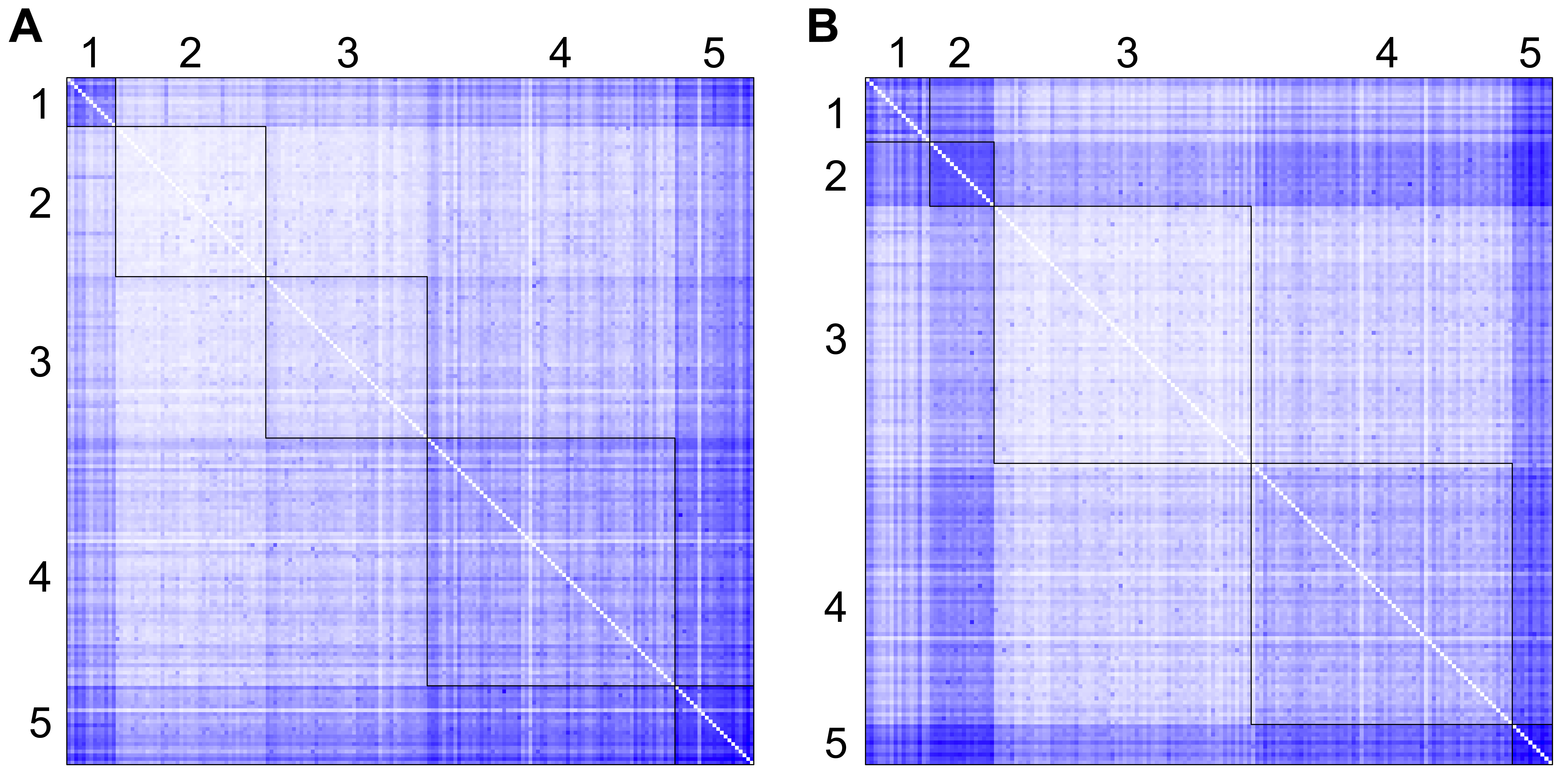}
     \vspace*{-2ex}
    \caption{Heatmaps showing the estimated genome-wide coregulation adjacency matrices, for (a) {\it BRCA1/2} wild-type (WT) individuals $\widehat{\mathbb{E}\mathbf{A}_p}^\text{WT}$, and (b) for individuals with {\it BRCA1/2} mutations (BRCAmut) $\widehat{\mathbb{E}\mathbf{A}_p}^\text{BRCAmut}$. Colour intensity indicates posterior target-gene model co-inclusion probability, i.e., strength of inferred coregulation between pairs of TFs. In each heatmap, TFs (i.e. coregulation network nodes) are arranged according to groupings inferred from the GDRPG model fit. Groups are arranged in order of mean local network modularity (from most positive to most negative), with the groups correspondingly numbered 1 to 5 along the margins of the adjacency matrices.}
    \label{GRPRGadj}
    \vspace*{-3ex}
\end{figure}

As genes act together in groups to carry out co-ordinated biological functions, we assume that there is a much smaller number than TFs than there are biological processes in which the TFs take part. Therefore, we assume that there is a low-rank approximation available for $\widehat{\mathbb{E}\mathbf{A}_p}$ via spectral decomposition. This provides theoretical justification for fitting latent-position network models such as the Generalised Random Dot-Product Graph (GRDPG) \cite{rubin2022statistical}, in order to find groups of TFs that act together to carry out biological functions. There are two important features of the GRDPG that make it appealing for identifying patterns of coregulation in this setting. (1) If the GDRPG is well specified (i.e., the assumption of the existence of a linear low-rank approximation holds), then the estimated latent positions of the nodes of the coregulation network (i.e., their vector locations relative to the origin in the spectral embedding) will asymptotically follow a mixture of multivariate-Gaussians. This justifies using {\it k-}-means for clustering in the {\it d-} dimensional Laplacian spectral embedding, as a robust equivalent to fitting a Gaussian mixture model with diagonal covariance matrices. (2) By including the eigenvectors corresponding to the largest eigenvalues from both ends of the spectrum (i.e., the most negative as well as the most positive), it is possible to model \emph{disassortative} as well as \emph{assortative } effects. Disassortativity in networks is often characterised by entities that may be grouped together due to their similar patterns of network connectivity, despite themselves not being connected directly to each other in the network, such as computer terminals. In our setting, disassortative grouping corresponds to pairs of TFs that have similar connectivity patterns, but appear together in a lower-than-expected number of models, conditional on the total number of models that the TFs both appear in. This is because we analyse the graph-Laplacian transformation of the estimated coregulation-network adjacency matrix, to account for heterogenous degree-distributions; hence, the node embeddings are adjusted for node degrees, as in the degree-corrected stochastic blockmodel \cite{karrer2011stochastic}.

\begin{figure}[!h]
    \vspace*{-3ex}
    \centering
    \hspace*{-2ex}\includegraphics[width=1.03\linewidth]{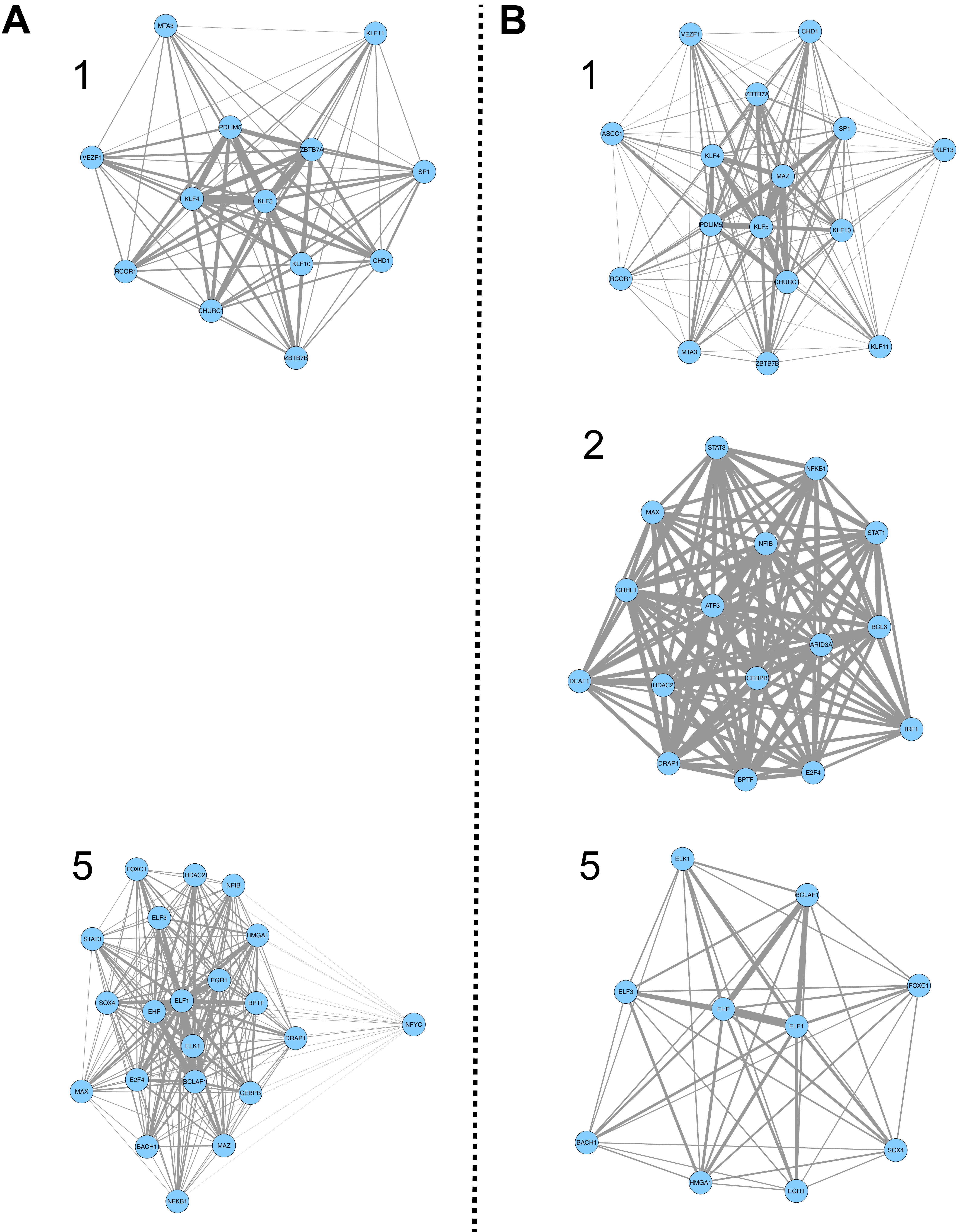}
     \vspace*{-1ex}
    \caption{Coregulation subnetworks, for (a) {\it BRCA1/2} wild-type (WT) individuals, and (b) for individuals with {\it BRCA1/2} mutations (BRCAmut). Subnetwork numbers correspond to the network communities / clusters numbered 1 and 5, and numbered 1, 2 and 5, in (respectively) Figure \ref{GRPRGadj}a and b. Widths of displayed coregulation network edges are proportional to the corresponding estimated posterior co-inclusion probabilities.}
    \label{GRPRGsubnets}
     \vspace*{-2ex}
\end{figure}

The heatmaps in Figure \ref{GRPRGadj} show the values in the estimated adjacency matrices $\widehat{\mathbb{E}\mathbf{A}_p}^\text{WT}$ (Figure \ref{GRPRGadj}a) and $\widehat{\mathbb{E}\mathbf{A}_p}^\text{BRCAmut}$ (Figure \ref{GRPRGadj}b), with nodes (TFs) ordered according to groupings inferred by the respective GRDPR model fits. We fit these models by regularised spectral clustering under the degree-corrected stochastic blockmodel \cite{qin2013regularized}, with the update that eigenvectors corresponding to the largest negative as well as positive eigenvalues are included in the Laplacian spectral embedding step \cite{rubin2022statistical}. We selected $d=13$ for the dimension of the Laplacian spectral embedding (\ref{lseEVs}), and we fitted these models defining 5 clusters / communities, with this hyperparameter chosen according to a maximum modularity criterion. The TFs (network nodes) are arranged in Figure \ref{GRPRGadj} according to groupings inferred from the GDRPG model fits, and these groups 1-5 are arranged in decreasing order of mean network modularity \cite{newman2006modularity}.

Figure \ref{GRPRGsubnets} shows the network communities / clusters identified by the GDRPG and shown in Figure \ref{GRPRGadj}, that stand out as having a high density of TF pairs with large posterior co-inclusion probabilities. Namely, clusters 1 and 5 for {\it BRCA1/2} wild-type (WT) individuals, and clusters 1, 2, and 5 for individuals with {\it BRCA1/2} mutations (BRCAmut). Cluster 1 for WT and cluster 1 for BRCAmut overlap very strongly, indicating consistent identification of underlying biological processes: All 13 of the TFs in cluster 1 for WT also appear among the 16 TFs in cluster 1 for BRCAmut (CHD1, CHURC1, KLF4, KLF5, KLF10, KLF11, MTA3, PDLIM5, RCOR1, SP1, VEZF1, ZBTB7A, ZBTB7B). These genes are mostly involved in cellular proliferation, as would be expected for the core gene-regulatory network module for progenitor cells such as these. Cluster 5 for WT and cluster 5 for BRCAmut also overlap very strongly: all 10 of the TFs in cluster 5 for BRCAmut also appear among the 21 TFs in cluster 5 for WT (BACH1, BCLAF1, EGR1, EHF, ELF1, ELF3, ELK1, FOXC1, HMGA1, and SOX4). Cluster 5 appears furthest to the right in Figure \ref{GRPRGadj} and hence has the lowest modularity, indicating the greatest amount of \emph{disassortativity}. This is likely because while the cluster 5 TFs have similar patterns of connectivity, they are selected in the same XGBoost target-gene model fits less often than would be expected conditional on the total number of model fits these TFs are selected in overall. As the cluster 5 TFs are involved with pluripotency, cell-fate choice, development, and metastasis, they likely act as complementary and alternative modulators of cellular function. Hence, many pairs of TFs in cluster 5 would not be expected to coregulate the same gene simultaneously.

Figure \ref{GRPRGsubnets} shows two clusters / communities (1 and 5) with a high density of large posterior co-inclusion probabilities for WT, both of which overlap strongly with two of the high-density clusters for BRCAmut. However, BRCAmut also has a third high-density cluster, namely cluster 2, that consists of the TFs ATF3, ARID3A, BPTF, BCL6, CEBPB, DEAF1, DRAP1, E2F4, GRHL1, HDAC2, IRF1, MAX, NFIB, NFKB1, STAT1, and STAT3. Many of these genes are known to have a role in cancer development and progression, e.g. via the JAK/STAT pathway \cite{long2024potential}. Hence, cluster 2 for BRCAmut (Figures \ref{GRPRGadj} and \ref{GRPRGsubnets}) may represent a key component of the master regulatory circuitry underlying hormone-receptor-negative malignancies in the breast.

\section{Discussion}
We have proposed a mathematical-biological model of gene coregulation, together with a nonparametric Bayesian procedure to fit this model. We have fit this gene coregulation network model to a large meta-study consisting of around $200000$ single-cell samples from individuals at elevated risk of breast cancer, and from the general population. To aid interpretation of the inferences from these data, we have also proposed a latent position model of this gene coregulation network. Building on recent advances in stochastic networks modelling, we identified both assortative as well as disassortative effects in the gene coregulation network, allowing us to delineate distinct differences in individuals at elevated risk of breast cancer, compared with the general population.

In future work, under the model $A^\star_{jkl}\sim f(\boldsymbol{\phi}^{(j)},\boldsymbol{\psi}^{(k)},\boldsymbol{\psi}^{(l)})$, we will estimate latent positions $\boldsymbol{\phi}^{(j)},\boldsymbol{\psi}^{(k)}\in\mathbb{R}_{\geq0}^d$ by tensor decomposition of the graph-Laplacian of $\widehat{\mathbb{E}\mathbf{A}^\star}$. This will allow interpretation of latent spaces $\boldsymbol{\phi}$ and $\boldsymbol{\psi}$ in terms of \emph{meta-programmes}, which are used to summarise latent factors according to biological processes. Meta-programmes have recently been shown to be highly interpretable and informative, resulting in novel findings in the cell-biology application area \cite{Gavish2023Hallmarks}. In particular, unsupervised learning of biological processes from similar connectivity patterns amongst TFs $k\in\{1,...,p'\}$ in the space of $\boldsymbol{\psi}^{(k)}$ will reveal important gene coregulatory programmes. These will allow delineation for the first time of important cellular control programmes that are frequently disrupted in the population of at-risk individuals who carry heterozygous {\it BRCA1} ({\it FANCS}) or {\it BRCA2} ({\it FANCD1}) mutations.

\section{References} 
\printbibliography[heading=none]

\section{Availability of data and code}
The breast-cancer at-risk datasets analysed in Section \ref{resultsSection} are available from:\\
\url{https://www.ncbi.nlm.nih.gov/geo/query/acc.cgi?acc=GSE161529}\\
\url{https://www.ncbi.nlm.nih.gov/geo/query/acc.cgi?acc=GSE174588}\\
\url{https://www.ncbi.nlm.nih.gov/geo/query/acc.cgi?acc=GSE195665}\\
\url{https://www.ncbi.nlm.nih.gov/geo/query/acc.cgi?acc=GSE198732}\\
\url{https://www.ncbi.nlm.nih.gov/geo/query/acc.cgi?acc=GSE180878}\\
\url{https://www.ebi.ac.uk/biostudies/arrayexpress/studies/E-MTAB-13664}\\
\url{https://www.ebi.ac.uk/biostudies/arrayexpress/studies/E-MTAB-9841}\\
\\
The posterior samples analysed in Section \ref{resultsSection} are available from:\\
\url{https://doi.org/10.5281/zenodo.20614871}\\
\url{https://doi.org/10.5281/zenodo.20615608}\\
\url{https://doi.org/10.5281/zenodo.20616075}\\
\url{https://doi.org/10.5281/zenodo.20616453}\\
\\
Code used to generate the posterior samples and summaries is available from:\\
\url{https://github.com/tombartlett/scBrCoregNet}\\

\end{document}